\documentclass[twocolumn]{aastex702}
\usepackage{amsmath}
\usepackage{url}
\usepackage{xcolor}

\newcommand{\dmu}{$\,\textrm{pc}\,\textrm{cm}^{-3}$}
\newcommand{\flux}{$\,\textrm{erg}\,\textrm{s}^{-1}\,\textrm{cm}^{-2}$}
\newcommand{\psr}{PSR~J0951+5006}

\begin{document}
\shorttitle{CHAMPSS Discovery of nearby \psr}
\shortauthors{Main et al.}

\title{A Nearby, Low-Luminosity Pulsar discovered with the CHIME All-Sky Multiday Pulsar Stacking Search (CHAMPSS)}
\correspondingauthor{Robert Main}
  \email{robert.main@nrc-cnrc.gc.ca}

\author[0000-0002-7164-9507]{Robert Main}
  \affiliation{Dominion Radio Astrophysical Observatory, Herzberg Astronomy \& Astrophysics Research Centre, National Research Council Canada, 717 White Lake Rd., Kaleden, BC, V0H 1K0 Canada}
  \email{robert.main@nrc-cnrc.gc.ca}
\author[0009-0009-9343-4193]{Wenke Xia}
  \affiliation{Department of Physics, McGill University, 3600 rue University, Montr\'eal, QC H3A 2T8, Canada}
  \affiliation{Trottier Space Institute, McGill University, 3550 rue University, Montr\'eal, QC H3A 2A7, Canada}
  \email{wenke.xia@mail.mcgill.ca}
\author[0000-0001-6748-5290]{Reynier Squillace}
  \affiliation{National Radio Astronomy Observatory, 520 Edgemont Rd, Charlottesville, VA 22903, USA}
  \affiliation{Department of Astronomy, University of Virginia, 530 McCormick Rd, Charlottesville, VA 22904, USA}
  \email{squillace@virginia.edu}
\author[0000-0003-4634-5453]{Lars K\"{u}nkel}
  \affiliation{Department of Physics, McGill University, 3600 rue University, Montr\'eal, QC H3A 2T8, Canada}
  \affiliation{Trottier Space Institute, McGill University, 3550 rue University, Montr\'eal, QC H3A 2A7, Canada}
  \email{lars.kuenkel@mcgill.ca}
\author[0009-0005-5370-7653]{Daniel Amouyal}
  \affiliation{Department of Physics, McGill University, 3600 rue University, Montr\'eal, QC H3A 2T8, Canada}
  \affiliation{Trottier Space Institute, McGill University, 3550 rue University, Montr\'eal, QC H3A 2A7, Canada}
  \email{daniel.amouyal@mail.mcgill.ca}
\author[0009-0007-0757-9800]{Alyssa Cassity}
  \affiliation{Department of Physics and Astronomy, University of British Columbia, 6224 Agricultural Road, Vancouver, BC V6T 1Z1 Canada}
  \email{acassity@phas.ubc.ca}
\author[0000-0001-6422-8125]{Amanda M.~Cook}
  \affiliation{Department of Physics, McGill University, 3600 rue University, Montr\'eal, QC H3A 2T8, Canada}
  \affiliation{Trottier Space Institute, McGill University, 3550 rue University, Montr\'eal, QC H3A 2A7, Canada}
  \affiliation{Anton Pannekoek Institute for Astronomy, University of Amsterdam, Science Park 904, 1098 XH Amsterdam, The Netherlands}
  \email{amanda.cook@mail.mcgill.ca}
\author[0000-0001-8384-5049]{Emmanuel Fonseca}
  \affiliation{Department of Physics and Astronomy, West Virginia University, P.O. Box 6315, Morgantown, WV 26506, USA }
  \affiliation{Center for Gravitational Waves and Cosmology, West Virginia University, Chestnut Ridge Research Building, Morgantown, WV 26505, USA}
  \email{emmanuel.fonseca@mail.wvu.edu}
\author[0000-0001-9345-0307]{Victoria Kaspi}
  \affiliation{Department of Physics, McGill University, 3600 rue University, Montr\'eal, QC H3A 2T8, Canada}
  \affiliation{Trottier Space Institute, McGill University, 3550 rue University, Montr\'eal, QC H3A 2A7, Canada}
  \email{victoria.kaspi@mcgill.ca}
\author[0009-0004-4176-0062]{Afrokk Khan}
  \affiliation{Department of Physics, McGill University, 3600 rue University, Montr\'eal, QC H3A 2T8, Canada}
  \affiliation{Trottier Space Institute, McGill University, 3550 rue University, Montr\'eal, QC H3A 2A7, Canada}
  \email{afrasiyab.khan@mcgill.ca}
\author{Calvin Leung}
  \affiliation{Miller Institute for Basic Research, University of California Berkeley, Berkeley, CA, 94720, USA}
  \affiliation{Department of Astronomy, University of California, Berkeley, CA 94720, USA}
  \email{calvin_leung@berkeley.edu}
\author[0000-0001-8845-1225]{Bradley W.~Meyers}
  \affiliation{Australian SKA Regional Centre (AusSRC), Curtin University, Kent Street, Bentley, WA 6102, Australia}
  \affiliation{International Centre for Radio Astronomy Research (ICRAR), Curtin University, Bentley, WA 6012, Australia}
  \email{bradley.meyers@curtin.edu.au}
\author[0000-0002-0940-6563]{Mason Ng}
  \affiliation{Department of Physics, McGill University, 3600 rue University, Montr\'eal, QC H3A 2T8, Canada}
  \affiliation{Trottier Space Institute, McGill University, 3550 rue University, Montr\'eal, QC H3A 2A7, Canada}
  \email{mason.ng@mcgill.ca}
\author[0000-0002-8912-0732]{Aaron B.~Pearlman}
  \affiliation{MIT Kavli Institute for Astrophysics and Space Research, Massachusetts Institute of Technology, 77 Massachusetts Ave, Cambridge, MA 02139, USA}
  \affiliation{Department of Physics, McGill University, 3600 rue University, Montr\'eal, QC H3A 2T8, Canada}
  \affiliation{Trottier Space Institute, McGill University, 3550 rue University, Montr\'eal, QC H3A 2A7, Canada}
  \email{aaron.b.pearlman@mit.edu}
\author[0000-0001-5799-9714]{Scott M.~Ransom}
  \affiliation{National Radio Astronomy Observatory, 520 Edgemont Rd, Charlottesville, VA 22903, USA}
  \email{sransom@nrao.edu}
\author[0000-0001-9784-8670]{Ingrid Stairs}
  \affiliation{Department of Physics and Astronomy, University of British Columbia, 6224 Agricultural Road, Vancouver, BC V6T 1Z1 Canada}
  \email{stairs@astro.ubc.ca}
\author[0000-0002-5815-6548]{Habtamu Menberu Tedila}
  \affiliation{Department of Physics, McGill University, 3600 rue University, Montr\'eal, QC H3A 2T8, Canada}
  \affiliation{Trottier Space Institute, McGill University, 3550 rue University, Montr\'eal, QC H3A 2A7, Canada}
  \email{habtamu.tedila@mcgill.ca}
\author[0009-0007-1877-1072]{Rémi Tellier}
  \affiliation{Department of Physics, McGill University, 3600 rue University, Montr\'eal, QC H3A 2T8, Canada}
  \affiliation{Trottier Space Institute, McGill University, 3550 rue University, Montr\'eal, QC H3A 2A7, Canada}
  \email{remi.tellier@mail.mcgill.ca}

\begin{abstract}
We report on \psr{}, a slow and isolated radio pulsar discovered with the Canadian Hydrogen Intensity Mapping Experiment (CHIME). This discovery was made through the CHIME All-Sky Multiday Pulsar Stacking Search (CHAMPSS) which performs a daily and stacked periodicity search for pulsars at 400--800\,MHz.  \psr{} has a total dispersion measure of 2.16$\pm$0.03 \dmu{}, implying a distance of $\sim 200\,$pc which is likely within the Local Bubble. 
The spindown properties obtained by timing give a characteristic age of $\tau_c > 4.0\times10^8\,$years, an inferred magnetic field of $< 8.5\times10^{10} \,\rm{G}$ (99.73\% limits) and place the pulsar within or beyond the theoretical death-valley for pulsar radio emission. 
With the Very Large Array using gated imaging, \psr{} is detected as a point source with peak flux density of $574 \pm 51$\,$\mu$Jy, and mean flux density of $83 \pm 13$\,$\mu$Jy.  At the dispersion measure inferred distance, this implies a pseudo-luminosity of $3.32$\,$\mu$Jy\,kpc$^2$, the lowest to date for a radio pulsar.
\psr{} is also seen as a coincident point source at 120--168\,MHz with LoTSS; an offset between the detection at LoTSS taken in 2016, and the VLA or timing positions, implies a tentative proper motion of $217\pm39$\,mas/yr, and space velocity of 205\,km/s.  No X-ray emission is detected with \textit{Chandra} or \textit{ROSAT} giving a limit on the blackbody temperature of kT $< 26\,$eV assuming an emission radius of 10\,km, or a limit of $f_{X}(0.5-7 \,\rm{keV})<7.3\times10^{-15}$\flux{} assuming power law emission with index $\Gamma = 2$.  Such old, low-luminosity pulsars are likely prevalent in the Milky Way, but generally not detectable; \psr{} is an exception because of its extreme proximity.

\end{abstract}
\section{Introduction}\label{sec:introduction}

To date, there are $>4000$ known radio pulsars \citep{atnf}\footnote{\url{https://www.atnf.csiro.au/research/pulsar/psrcat/}}.  The majority are within the Galactic Plane where pulsars are expected to originate, and is the region targetted by several of the most successful pulsar surveys (e.g. \citealt{manchester+01_parkesmultibeam, han+21_GPPSdesign, padmanabh+23_MMGPS}).  However, nearby pulsars provide a unique opportunity to study neutron stars in detail, and may be found at all Galactic latitudes.  X-ray thermal emission and ultraviolet counterparts can be seen for nearby pulsars, and can test models of neutron star cooling (see \citealt{yakovlev+04} for a review).  Precise distances through trigonometric parallax, combined with electron column density through dispersion, directly measure electron density within the Local Bubble.  Few such nearby neutron stars are known, roughly a dozen to date within 300\,pc.

The Canadian Hydrogen Intensity Mapping Experiment (CHIME) telescope, provides a unique opportunity to discover nearby pulsars through the entire Northern hemisphere.  CHIME is comprised of $4\times100$\,m parabolic cylinders oriented north-south \citep{chime-overview}, operating as a drift-scan telescope of the full northern sky above declinations of $-10^{\circ}$. 

The CHIME/FRB experiment \citep{chimefrb18} performs a realtime search for fast radio bursts (FRBs), in a datastream of 0.98304\,ms, 16384 channels across 400--800\,MHz.  The CHIME All-Sky Multiday Pulsar Stacking Search (CHAMPSS, \citealt{champss_overview}) taps off of the CHIME/FRB datastream to perform a daily and stacked power spectra search, sensitive to intermittent and faint sources.  CHAMPSS has finished stacking to 1-month depth on all sightlines above declinations of -$10^{\circ}$ with $>60$ pulsar discoveries to date\footnote{CHAMPSS discoveries are maintained here: \url{https://chime-sps.github.io/pulsars\_webpage/pulsars/}}.  

Here we report the discovery, timing, and X-ray follow up of \psr{}, a nearby neutron star which appears to be the least radio-luminous pulsar known. We discuss the discovery, timing, and radio observations in Section \ref{sec:observations}, X-ray analysis in Section \ref{sec:Xray}, discuss our results in Section \ref{sec:discussion}, with conclusions and future prospects in Section \ref{sec:conclusions}.  All limits quoted throughout the paper are one-sided 99.73\% limits.

\section{Observations and Analysis}
\label{sec:observations}


\subsection{Discovery}
\label{sec:discovery}
\psr{} was found in a power spectrum search by CHAMPSS, with 31 days stacked covering 2026-01-06 to 2026-02-07.  The pulse candidate was 10.0\,$\sigma$ in the stacked power spectrum, at $F0=2.370$\,Hz, DM=2.23\dmu{}, and was confirmed at $31\,\sigma$ after a multiday phase alignment search.  The low DM was immediately interesting, at discovery comparable to the lowest seen in a pulsar to date (PSR~J0108$-$1431, DM$=2.2\pm0.1$\dmu, \citealt{posselt+23_TPAcensus}), and significant below the next lowest -- the millisecond pulsar J0437$-$4715 (DM=2.65\dmu). During the time of writing, PSR J0311+1402 (a 41-s pulsar first discovered by ASKAP, \citealt{wang+25_41spulsar}) was seen by LOFAR to have DM=$1.402\pm0.004$\dmu, the lowest to date for a pulsar.

Galactic electron density models place \psr{} extremely nearby; YMW16 \citep{ymw16} or NE2025 \citep{ne2025} give $d=200$\,pc, $d=216$\,pc respectively.  Both distance estimates are within the boundary of the Local Bubble, which along this sightline extends to 270\,pc as mapped from Gaia dust extinction \citep{pelgrims+20}.

To localize \psr{} before we had a position through timing, we tiled four digital tracking beams from CHIME/Pulsar around the source's detection position. We measured the signal-to-noise (SNR) in each beam, fitting the sky position that best reproduces the measured SNRs with our beam model, providing an $\sim$arcminute-precision localization and position RA=09:51:14.4, Dec=+50:07:30.0.  Importantly, the uncertainty is smaller than the ACIS chip sizes, and the VLA primary beam at L-band; we used this position to point our VLA and \textit{Chandra} observations described in Sections~\ref{sec:vla} and \ref{sec:chandra}.

\begin{figure*}[t]
\includegraphics[width=1.0\textwidth]{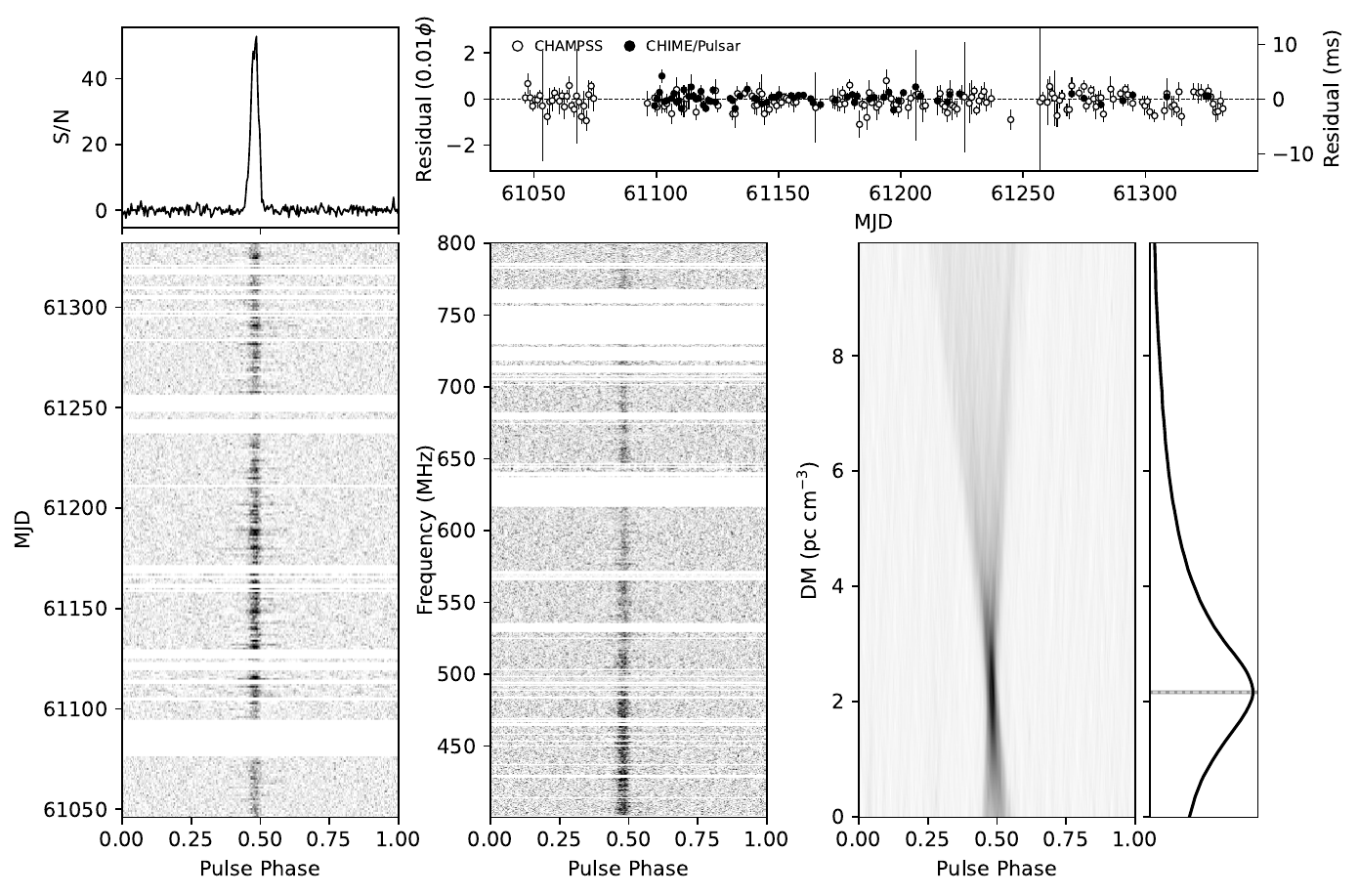}
\caption{\psr{} as observed by CHAMPSS.  
\textit{Bottom-Left:} Frequency averaged pulse profile intensity vs time, with one profile per day. \textit{Top-left:} Full time and frequency averaged profile.
\textit{Top-right:} Times-of-arrival from CHAMPSS and CHIME/Pulsar data, given our best timing solution shown in Table \ref{tab:ephemeris}.
\textit{Bottom-middle:} Pulse profile intensity vs frequency, with off-pulse divided out, averaged over all CHIME/Pulsar observations.
\textit{Bottom-right:} CHIME/Pulsar time and frequency averaged pulse profile with varying DM, and the $\chi^2$ of the summed profile shown in the right panel.  The best-fit DM and uncertainty from bootstrapping is shown as the shaded horizontal region on the right, described in Section \ref{sec:DMfit}.  We exclusively use CHIME/Pulsar data for the spectrum and DM measurement, as \psr{} can be centred in the beam as opposed to the static CHAMPSS beams.
}
\label{fig:PulsePanorama}
\end{figure*}

\subsection{Timing}
\label{sec:timing}
Following discovery, \psr{} was added into the CHIME/Pulsar probabilistic timing queue \citep{chime_pulsar}.  The source was timed in the way described in \citet{champss_overview} with PINT;
the times-of-arrival (TOAs) are obtained using either CHIME/Pulsar or CHAMPSS at near-daily cadence, a single full-band TOA per day.  CHAMPSS data are formed from the closest CHIME/FRB beams during the transit, and are fixed to the 0.98304\,ms time resolution, and use incoherent de-dispersion. CHIME/Pulsar data are from a tracking beam formed on the precise source position, folded from raw voltage (baseband) data with 2.56\,$\mu$s time resolution, using coherent de-dispersion.  As such, CHIME/Pulsar data have increased S/N, particularly at high frequencies as the beam is centred on the source, and improved phase resolution.  When data from both backends are taken during a transit, only CHIME/Pulsar data are used in our analysis.

We fit the TOAs with a Markov chain Monte Carlo sampler twice: once with the position free, independent of any imaging, and once with a Gaussian prior on the position from the gated VLA detection (Section \ref{sec:vla}). Both timing solutions are given in Table \ref{tab:ephemeris}. The free timing position agrees with the VLA position to within $1\sigma$; all limits quoted below use the VLA position prior.  The pulsar is shown in Figure \ref{fig:PulsePanorama}, its profile in time, frequency, the TOA residuals, and the DM from $\chi^2$ maximization of the profile (described in Section \ref{sec:DMfit}).

This paper takes all observations until 2026-10-18, when CHIME was taken offline for an X-engine upgrade, giving an observing span of 285 days to date. \psr{} is well modelled simply with a spin frequency, while fitting for position. The spindown $\dot{P}$ is still not measurable, resulting in limits on the inferred surface magnetic field, the characteristic age, and spindown luminosity, and placing the pulsar near or beyond most theoretical pulsar ``death lines'' (e.g. \citealt{zhang+00}). The proper motion is not observable in this short span of timing, but we are able to infer it from the pulsar's identification in a LoTSS image from $\sim 10$\,years previous (described in Section \ref{sec:lotss}).

\subsection{Flux density with CHIME}
To measure the flux density in the 400-800\,MHz band, we use CHIME/Pulsar data calibrated using a nearby flux calibrator. The method is detailed in \citet{Dong_2024} and previously used for CHAMPSS discoveries in \citet{champss_overview}, and we briefly summarise here. We take 3C196 (J0813+4813) as the closest recorded flux calibrator; using on/off scans of the calibrator, along with sky temperature from \citep{haslam+82}, we solve for the system-effective flux density (SEFD) across frequency. Then, taking \psr{} at the VLA position (see Sec \ref{sec:vla}), we apply the SEFD to the off-pulse (excluding $\phi=0.430–0.535$), then average all observations over time for the 3\,minutes closest to zenith. We measure an averaged flux density at 600\,MHz of $S_{\rm 600\,MHz} = 0.39\pm0.03\,$mJy. 

\begin{table}
\caption{Timing Parameters of \psr{}. Two timing fits are given: one with the position free, independent of the imaging, and one with a Gaussian prior on the position from the gated VLA detection (Section \ref{sec:vla}; 09:51:02.079, +50:06:53.165, with $1\sigma$ uncertainties of $0.19''$ in RA and $0.18''$ in Dec). Uncertainties are $1\sigma$. The frequency/period derivative is not yet measurable in either fit, resulting in limits on spindown energy, surface dipole magnetic field, and characteristic age; these are 99.73\% one-sided limits from the fit with the VLA position prior. The flux densities come from the CHIME data, as well as likely associations in LoTSS and VLA images.  The proper motion is inferred from the offset between the LoTSS and VLA positions, described in Section \ref{sec:lotss}.}
\footnotesize
\setlength{\tabcolsep}{3pt}
\begin{tabular}{lcc}
\hline\hline
 & Position Free & VLA prior \\
\hline
RA (J2000) & 09:51:02.10(4) & 09:51:02.08(2) \\
Dec (J2000) & +50:06:53.3(2) & +50:06:53.2(1) \\
F (Hz) & $2.37037546226(8)$ & $2.37037546228(6)$ \\
$\dot{\rm{F}}$ ($10^{-17}$\,Hz\,s$^{-1}$) & $-1.0 \pm 4.8$ & $-3.0 \pm 2.4$ \\
P (s) & \multicolumn{2}{c}{$0.42187409375(1)$} \\
$\dot{\rm{P}}$ ($10^{-17}$) & $0.2 \pm 0.9$ & $0.5 \pm 0.4$ \\
$\chi^2_{\rm red}$ & 1.10 & 1.10 \\
\hline
DM ($\mathrm{pc\,cm^{-3}}$) & \multicolumn{2}{c}{$2.16(3)$} \\
EPHEM & \multicolumn{2}{c}{DE440} \\
CLOCK & \multicolumn{2}{c}{TT(BIPM2025)} \\
PEPOCH (MJD) & \multicolumn{2}{c}{61189} \\
MJD range & \multicolumn{2}{c}{61046---61331} \\
Number of TOAs & \multicolumn{2}{c}{239} \\
\hline
\multicolumn{3}{c}{Derived Quantities} \\
\hline
$l$ (deg) & \multicolumn{2}{c}{$166.56$} \\
$b$ (deg) & \multicolumn{2}{c}{$48.83$} \\
$d_{\rm YMW16}$ (kpc) & \multicolumn{2}{c}{$0.200$} \\
$d_{\rm NE2025}$ (kpc) & \multicolumn{2}{c}{$0.216$} \\
$\dot{E}$ ($\mathrm{erg\,s^{-1}}$) & \multicolumn{2}{c}{$< 8.8 \times 10^{30}$} \\
$\tau_c$ (yr) & \multicolumn{2}{c}{$> 4.0 \times 10^{8}$} \\
$B_{\rm Surf}$ (G) & \multicolumn{2}{c}{$< 8.5 \times 10^{10}$} \\
$S_{150\,MHz}$ (mJy) & \multicolumn{2}{c}{$0.70\pm0.05$} \\
$S_{600\,MHz}$ (mJy) & \multicolumn{2}{c}{$0.39\pm0.03$} \\
$S_{1500\,MHz}$ (mJy) & \multicolumn{2}{c}{$0.083\pm0.013$} \\
$\mu_\alpha\cos\delta$ ($\mathrm{mas\,yr^{-1}}$) & \multicolumn{2}{c}{$217 \pm 39$} \\
$\mu_\delta$ ($\mathrm{mas\,yr^{-1}}$) & \multicolumn{2}{c}{$6 \pm 39$} \\
\hline
\end{tabular}
\label{tab:ephemeris}
\end{table}

\subsection{DM refinement}
\label{sec:DMfit}
To refine the DM, we took two approaches $-$ maximizing the $\chi^2$ of the summed profile as a function of DM, and a TOA-based measurement.  For both measurements, we restrict ourselves exclusively to days with CHIME/Pulsar data, due to their improved pulse phase resolution and S/N at the top of the CHIME band, creating a stacked archive across all observations of I(frequency, $\phi$).

For the former, we summed every observation to form a high S/N folded profile $I(\text{frequency, phase})$.  We dedispersed this folded profile to a range of DM trials from 0--10\dmu, shown in Figure \ref{fig:PulsePanorama}, and found the peak which maximized the $\chi^2$ of the frequency-summed profile.  To estimate the DM uncertainty, we performed a bootstrap with 1000 samples, creating the profile from a random subset of observations with replacement, and fitting the DM in each.  The best fit DM with uncertainty is $\textrm{DM}=2.160\pm0.031$\dmu.

For the TOA-based DM measurement, we use the standard 1D template, correlated against the stacked I(frequency, $\phi$) archive in 8 equal sub-bands of 50\,MHz each.  We perform an error-weighted fit of the DM to these TOAs across frequency, resulting in DM$=2.177 \pm 0.023$\dmu{}. This is consistent with the $\chi^2$ derived DM above, but we caution that it does not take into account possible profile evolution.  We adopt the $\chi^2$-maximizing DM throughout.

\subsection{VLA}
\label{sec:vla}

We obtained Director's Discretionary Time to observe the field around \psr{} with the Very Large Array's (VLA) L-band receiver in YUPPI fold-mode using our timing solution.
The observation occurred on May 19th, 2026, with the telescope in A-configuration.
We observed 3C 147 for $\sim$\,13\,min for flux calibration and \psr{} for $\sim$\,28\,min with phase calibration on PSR J0958+4725.

The raw data were gated into 16 phase bins, which we combined into time- and frequency-integrated binned images using \texttt{sdmpy}'s \texttt{bdf\_bin\_split.py} routine\footnote{\url{https://github.com/demorest/sdmpy/}. Accessed August 21st, 2026}.
We then reduced the averaged visibilities using VLA pipeline version 2025.1.0.36 within the Common Astronomy Software Applications (CASA) version 6.6.6-18, and excised RFI with CASA's \texttt{RFlag} sliding window statistical flagging algorithm.
We used the results from the CASA pipeline's treatment of the averaged image to calibrate and clean the binned images, and applied a second round of \texttt{RFlag} to each binned image in turn.

In this initial run of \texttt{bdf\_bin\_split.py}, we removed the mean visibilities from each bin such that the binned images only show pulsed sources.
The fourth phase bin contained a point source coincident with the CHAMPSS timing coordinates of \psr{} not present in the other bins.
We fit a simple centroid to these coordinates using SAO DS9~\citep{Joye_2003, Fruscione_2026}.

\begin{figure}
\includegraphics[width=1.0\columnwidth]{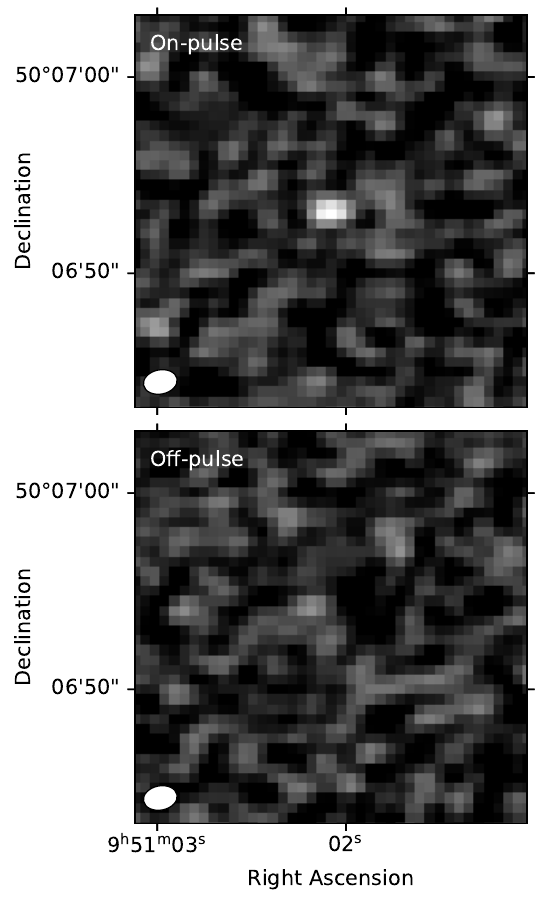}
\caption{
Gated VLA images of \psr{}.
\textit{Top:} Gate where the majority of pulse flux is contained, with peak flux density of $574 \pm 51$\,$\mu$Jy
\textit{Bottom:} Average of the off-gates, consistent with noise.  Both images are normalized by the RMS of the image.
}
\label{fig:VLAimage}
\end{figure}

Having identified the approximate coordinates of \psr{}, we reran the above routine without mean subtraction.
In each binned image, we fit the beam shape to the peak flux density in a small window around the preliminary coordinates.
We chose the bin with the highest measured flux density and took the fit coordinates in this bin to be the location of the pulsar in our VLA image.
Finally, we carried out forced photometry on all bins using these coordinates and obtained a peak flux density of 574.3\,$\mu$Jy $\pm$ 51.2\,$\mu$Jy and a mean flux density of 83.5\,$\mu$Jy $\pm$ 12.8\,$\mu$Jy.
Example VLA images are shown in Figure \ref{fig:VLAimage}.

\subsection{LoTSS}
\label{sec:lotss}

The LOw-Frequency ARray (LOFAR) Two-metre Sky Survey (LoTSS) provides deep, 120--168\,MHz imaging of the northern sky, down to $100\,\mu$Jy/beam sensitivity \citep{shimwell+26_lotss}.  We view the LoTSS field surrounding \psr{}, finding a coincident but slightly offset point source.

To determine the position and flux densities, we fit for the centroid of the LoTSS point source. Starting at the peak pixel, we fit a 2D elliptical Gaussian with arbitrary tilt.  We obtain a Gaussian with $7.3''\times5.9''$, similar to the expected $6$'' beam size, consistent with a point source.  To obtain the uncertainties, we include the 0.25" systematic error for this declination, and the position error as FWHM / (2S/N) = 0.218'' \citep{shimwell+26_lotss}, adding these in quadrature, giving a position of 09h51m01.86s +50d06m53.11s withuncertainty in both directions of $0.33$''.  The LoTSS image is in units of Jy/beam, and the fit amplitude is $0.704\pm0.050$\,mJy/beam, which includes the 6\% random flux density scale error for LoTSS DR3 \citep{shimwell+26_lotss}.  Given the chance alignment and plausibly similar flux density, this is highly likely \psr{}.

\begin{figure}
\includegraphics[width=1.0\columnwidth]{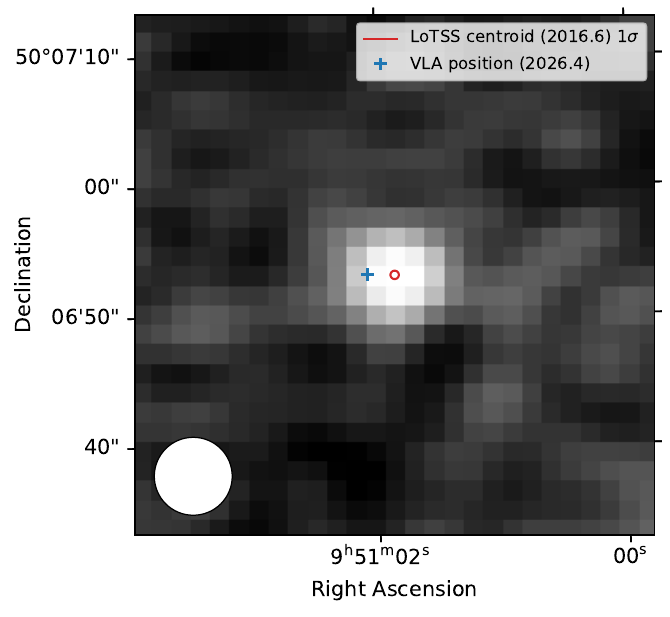}
\caption{
LoTSS image at the position of \psr{}.  The clear coincident point source is likely the pulsar; the LoTSS image precedes the CHAMPSS discovery by $>10$ years, and the position offset from the 10-year baseline can be used to infer a tentative proper motion corresponding to a transverse velocity of $\sim 205$\,km/s, as described in Section \ref{sec:lotss}.
}
\label{fig:LoTSSimage}
\end{figure}

The LoTSS image is a mosaic, with the middle observation taken in 2016-08-16.  The offset of 2.12$''$ between the LoTSS and VLA positions implies a proper motion of $\mu_{\alpha} \cos\delta = 217\pm39$\,mas/yr, $\mu_{\delta} = 6\pm38$\,mas/yr, and a projected space velocity of $v_{\rm pm} \approx 205\,\rm{km/s}$ assuming a distance of 200\,pc.  We show the LoTSS image, with timing position overlaid in Figure \ref{fig:LoTSSimage}.

At the source's distance, the proper motion may induce a measurable $\dot{P}$ through the Shklovskii effect \citep{shklovskii70}. With the distance, proper motion quoted above, this gives $\dot{P}_{Sh} \approx 1.0\times 10^{-17}$. This value is currently below the limit on $\dot{P}$, but would be significantly measurable within 1--2 years of timing if it turns out to be larger than the currently unknown intrinsic $\dot{P}$. We note that $\dot{P}$ from differential Galactic acceleration is expected to be sub-dominant. Since \psr{} is so nearby and at high Galactic latitude the differential acceleration will be dominated by the disk potential. Using the formulation of \citep{laxaridis+09}, we estimate the differential acceleration $K_{z} \sin{\beta} \approx 2\times10^{-9}$\,cm\,s$^{-2}$, and $\dot{P}_{\rm Gal} = P K_{z} \sin{\beta} / c \approx 2\times10^{-20}$.

\section{X-ray Analysis} 
\label{sec:Xray}

In this Section, we constrain the blackbody temperature, and non-thermal powerlaw emission of \psr{} through non-detections with \textit{ROSAT} and \textit{Chandra}.  We note that the pulsar is not in the released half of the eROSITA sky \citep{merloni+24_erosita}.

\subsection{ROSAT}
\label{sec:rosat}

We analysed data of the field surrounding \psr{}, from the \textit{ROSAT} All-Sky Survey \citep{rosat_allskysurvey}.  There is 526\,s of exposure in this field, in energy range of 0.1--2.4\,keV.  Using the analytic point spread function from \citet{boese00_rosatpsf}, centred on the VLA position, we measure the count rate in a background annulus of $4-12'$, and in a source aperture with $2'$ radius - chosen to maximize the expected count-rate, enclosing 67\% of the expected counts.

There are 10 counts in the aperture, against 8.9 expected from the background, a non-detection.  With the count rates from the aperture, background, we use the aperture-photometry tool aprates \citep{primini+14} in \textsc{ciao} (v4.18.0), giving a count rate limit of $<0.0403$\,cts/s at 99.73\%.

The full Galactic column density on this sightline is $n_H \approx 0.96\times10^{20}\,\rm{cm}^{-2}$ \citep{dockey+lockman90}, which serves as an upper limit for a source at $\sim 200$\,pc. To constrain the source temperature, we fit an absorbed blackbody fixed to this $n_H$. The observed flux will depend on the temperature and the emitting radius.  For each emitting radius, we compute the expected 0.1--2.4\,keV count rate over a range of temperatures from $0.01-1\,$keV, in \textsc{sherpa}, and an absorbed blackbody model \textsc{xstbabs}$\times$\textsc{xsbbodyrad}, and find the temperature which corresponds to our count rate limit.  For direct comparison with \citet{olausen+13}, we compute at emitting radius of 10\,km, which results in a temperature constraint of $kT < 26\,$eV.  As blackbody luminosity scales with $T^4$, and since the $n_H$ upper limit is not distance dependent, the temperature constraint is not highly distance dependent, giving $24$ eV at 150\,pc and $28$ eV at 250\,pc.

\subsection{Chandra}
\label{sec:chandra}

Following discovery of the source, we obtained 20\,ks of Director's Discretionary Time with the \textit{Chandra} X-Ray Observatory.  The observations used ACIS-S3, centred on RA=09:51:14.4, Dec=+50:07:30.0 (our best position at the time of scheduling described in \ref{sec:discovery}).

\begin{figure}
\includegraphics[width=1.0\columnwidth]{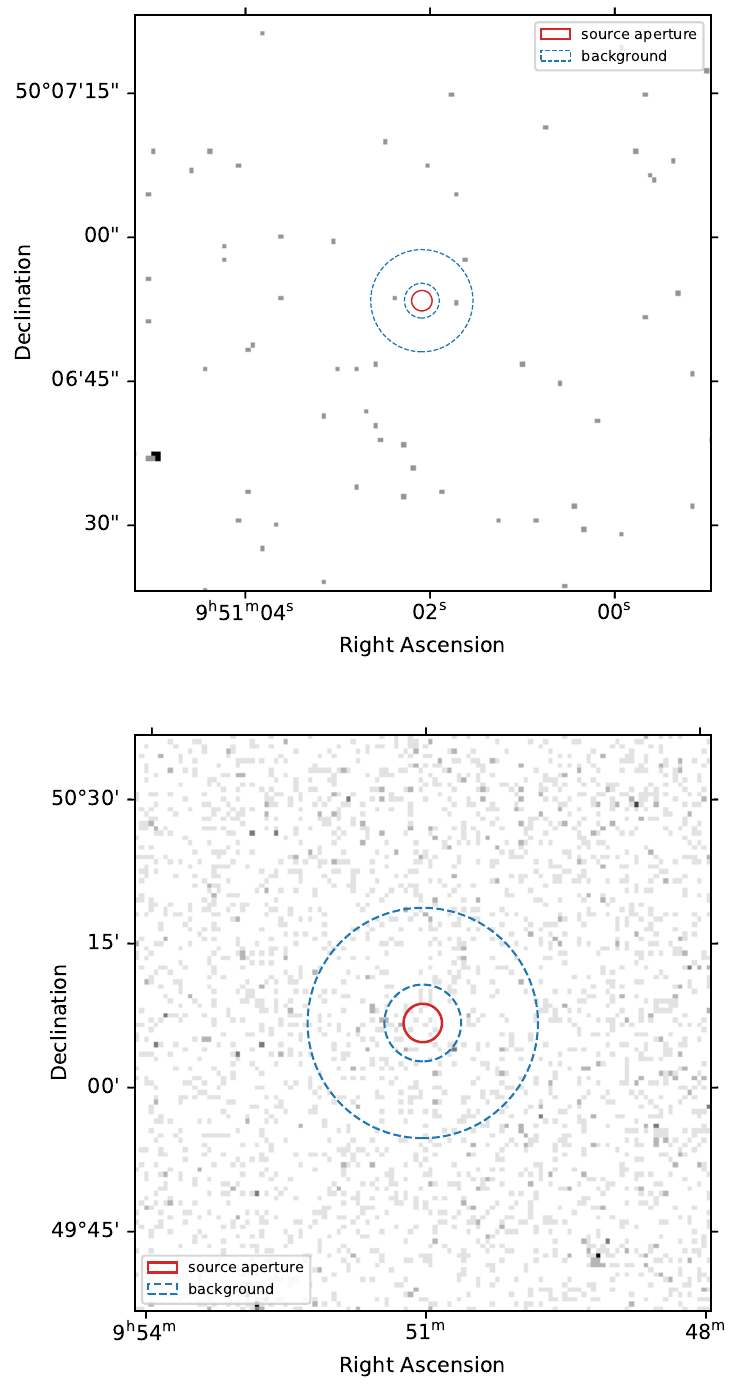}
\caption{
X-ray images surrounding the position of \psr{}.
\textit{Top:} ACIS-S3 \textit{Chandra} Observation at 0.5--7.0\,keV, 19.8-ks duration.  The box is 3" in radius surrounding the VLA position; no X-ray emission is seen at the location of the pulsar.
\textit{Bottom:} \textit{ROSAT} Observation at 0.1--2.4\,keV, 526 s duration, with timing. The source and background annuli for the temperature constraints in Section \ref{sec:rosat} are overlaid.
Non-detections at Chandra constrain the magnetospheric emission, while \textit{ROSAT} non-detection places a more stringent upper limit on the blackbody temperature, as described in Section \ref{sec:Xray}.
}
\label{fig:Xrayimages}
\end{figure}

We reprocessed the data using the \textsc{ciao} script \textsc{chandra\_repro}, with \textsc{caldb} v4.18.0. No photons are seen at the position of \psr{} within the \textit{Chandra} point spread function in the energy range 0.5--7.0\,keV; the surrounding field is shown in the top panel of Figure \ref{fig:Xrayimages}.
We use \textsc{srcflux} in the 0.5--7.0,keV band with its default regions: a source circle of radius $1.07$'', which encloses 90\% of the PSF at 1,keV, and a background annulus of $1.8-5.3$''.


From our non-detection, the effective 99.73\% confidence limit is $<5.92$ counts for a Poisson process.  We constrain the X-ray properties assuming two models, both fixed to this distance and $n_H$.  First is an absorbed blackbody as above, but restricted to the 0.5--7.0\,keV count rate. At emitting radius of 10\,km, we obtain a temperature constraint of $kT < 59\,$eV; the soft-response of \textit{Chandra} is highly degraded due to contaminant build up, and the temperature is better constrained by \textit{ROSAT}.

Secondly we fit an absorbed power law.  In this case, the emitting flux depends on the power law index.  We use a model of \textsc{xstbabs}$\times$\textsc{xspowerlaw}, fixed to at a standard power law index of $\Gamma = 2$.  This leads to constraints on the X-ray flux within the band of $F_{X} < 7.3\times10^{-15}$ \flux{}, and luminosity constraint of $L_x < 3.5\times10^{28}$ erg/s.

\section{Discussion}
\label{sec:discussion}

\begin{figure}
\includegraphics[width=1.0\columnwidth]{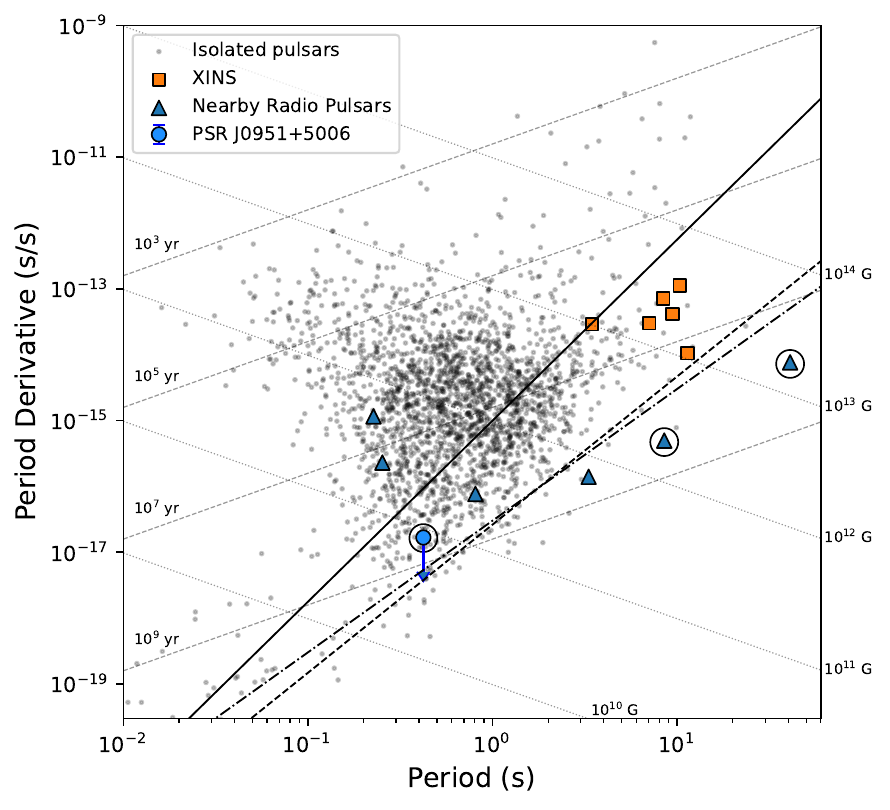}
\caption{ $P-\dot{P}$ diagram of all known isolated pulsars taken from the ATNF Pulsar Catalogue \protect{\citep{atnf}}.  Pulsars with $DM < 3.5$\dmu are marked in blue; the circled sources do not have measurable X-ray emission.  The XINS are denoted in orange and clearly inhabit a distinct part of parameter space.  Timing parameters of the XINS are taken from \citet{bogdanov+24}.  The solid dashed line is the theoretical  death-line for a pure dipole \citep{cr93}, and dashed and dash-dotted lines are two theoretical death-lines from \protect{\citealt{zhang+00}}, of a vacuum gap model and a space-charge-limited flow model, with a multipolar field; the area enclosed is often called the ``death-valley'' in which it is increasingly difficult to produce coherent radio emission \protect{\citep{rea+24}}.
}
\label{fig:PPdot}
\end{figure}

We investigate \psr{} in context with the pulsar population.  We show the $P-\dot{P}$ diagram in Figure \ref{fig:PPdot}, along with other nearby isolated pulsars, and X-Ray Isolated Neutron Stars (XINS).  It is near the population of slow pulsars, with the limit on $\dot{P}$ placing it at the low end of the distribution.  It is well beyond the theoretical death line of radio emission for a pure dipole \citep{cr93}, and near or beyond the most permissive death lines from \citet{zhang+00}, corresponding to a vacuum gap model and a space-charge-limited flow model, with multipolar fields. The area between these lines is often called the ``death-valley'' in which radio emission becomes more difficult to produce, quoted regularly in long-period transient literature (e.g. \citealt{rea+24}). The other two nearby pulsars without X-ray detections are beyond these death lines.  Of the nearby pulsars, \psr{} has by far the lowest inferred B-field, probing a unique part of this parameter space.

\begin{figure}
\includegraphics[width=1.0\columnwidth]{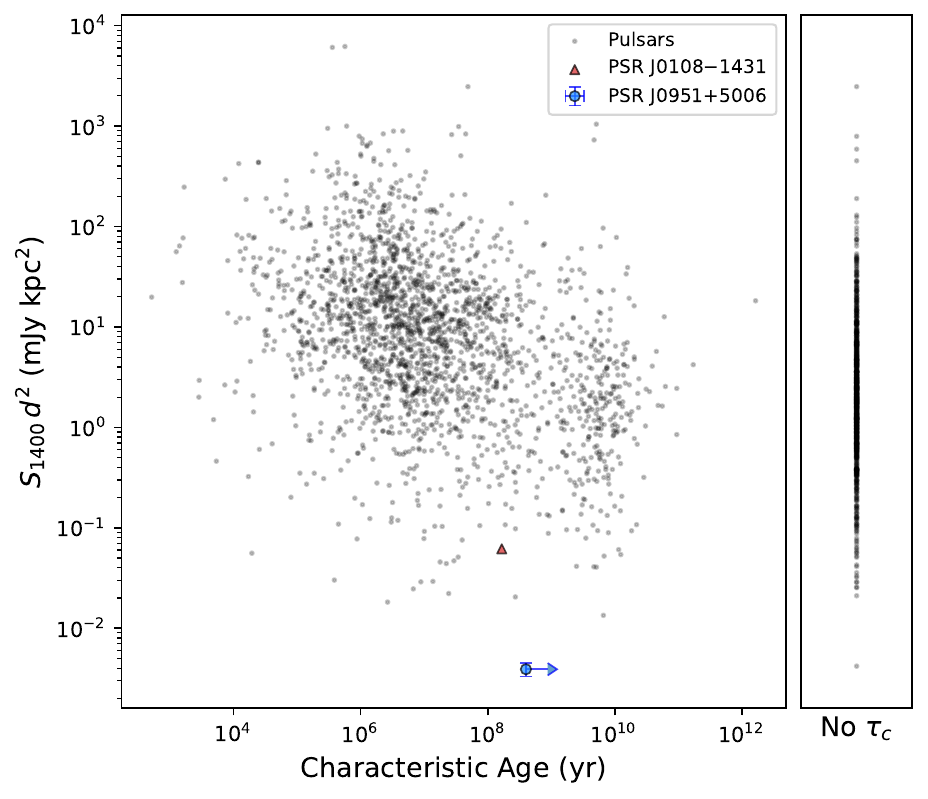}
\caption{
Pseudo Luminosity of all pulsars in the ATNF pulsar catalogue plotted against their characteristic age, using their quoted S1400 flux density and distance from NE2025 \protect{\citep{ne2025}}. Pulsars without a known characteristic age are shown in the right panel. \psr{} is the lowest luminosity pulsar in this space, suggesting a large undiscovered population of faint pulsars within the Milky Way. PSR~J0108$-$1431 is also marked in this plot, which at the time of its discovery was the luminosity pulsar known \protect{\citep{tauris+94}}.
}
\label{fig:luminosity}
\end{figure}

We also compare the luminosity of \psr{} against those of the known pulsar population.  For easiest comparison, we use the L-band flux from the VLA detection, which implies a pseudo-luminosity of $3.32$\,$\mu$Jy\,kpc$^2$.  We take the NE2025 distance measurement for all pulsars in the ATNF pulsar catalogue with published values of $S_{1400}$, plotting against characteristic age in Figure \ref{fig:luminosity}, and excluding known RRATs (as labelled in ATNF, and in the FAST-GPPS RRAT list) for which the average radio luminosity is difficult to directly compare.  \psr{} is the lowest luminosity pulsar in this space, the closest being nearby FAST-GPPS pulsar discoveries.

Of the nearby pulsars, several others have been detected in X-rays. 
The XINS are by definition detected in X-rays, most having high fluxes of $F_{X, 0.1-2.4\rm{keV}}>10^{-13}$\flux{}, multiple orders of magnitude brighter than \psr{}. Of known radio pulsars, PSR~J0108$-$1431 (DM=$2.2\pm0.1$\dmu) had a detection of 53 counts in a 30-ks \textit{Chandra} observation, primarily in a non-thermal power law component \citep{pavlov+09}, in contrast to \psr{}.  Other nearby radio pulsars B0950+08 \citep{zavlin+04}, B1929+10 \citep{becker+06} are bright in X-rays with 0.5--7.0\,keV fluxes of $F_X>10^{-13}$\flux{}.
PSR~J2144$-$3933 is the closest analogue to \psr{}, as the other nearby source ($d=165^{+17}_{-14}\,$pc \citealt{deller+09}) without X-ray detection, and a limit of $F_X(0.5-2.0\rm{keV}) < 2.5 \times 10^{-15}$\flux{} assuming a powerlaw with index $\Gamma=2$ \citep{tiengo+11}. It is well beyond most death lines, but is however $10\times$ more luminous in the radio band than \psr{}.

Neutron star cooling probes the composition and equation of state of the supernuclear core \citep{lp01}. Soon after birth, neutrino emission from the core dominates cooling, at a rate that depends on the exact cooling process in the ultradense core (i.e., the direct Urca process; \citealt{lpp+91}); photon emission from the surface then takes over after $\sim10^5$--$10^6\,$yr, and the temperature drops steeply \citep{yakovlev+04}. If residual heat is the only source, a neutron star should become undetectably cold ($T_S \lesssim 10^4\,$K) within $\sim10^7\,$yr. However, reheating processes may keep the star warm: magnetic field decay in young, high-$B$ pulsars deposits heat in the crust \citep{pmg09, olausen+13}, while at older ages the X-ray emission is expected to be dominated by polar cap reheating from magnetospheric particles, producing $\sim10^6\,$K hot spots \citep{hm02}. This mechanism is poorly understood, and particle-acceleration models predict heating luminosities differing by several orders of magnitude between middle-aged and old pulsars \citep{hmz02, cr93}.  \citep{potekhin+20} compare cooling curves against existing measurements, finding observational agreement for models where neutron superfluidity in the stellar core is weak.

\begin{figure}
\includegraphics[width=1.0\columnwidth]{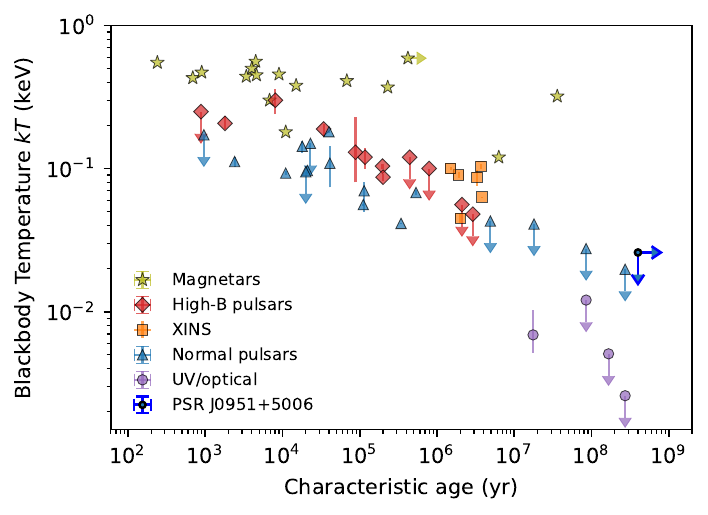}
\caption{
Characteristic age vs blackbody temperature for pulsars, magnetars, and XINS, with \psr{} included.  Adapted from \protect{\citealt{olausen+13}}, with additional UV measurements.  \psr{} is the oldest pulsar in the sample, with a temperature limit comparable to the most stringent X-ray temperature constraints.
}
\label{fig:tempvsage}
\end{figure}

With this context, we follow \citet{olausen+13} in plotting the constraints on blackbody temperature and age alongside other pulsars and magnetars for which thermal emission has been measured or constrained, shown in Figure \ref{fig:tempvsage}.  \psr{} has the highest characteristic age in this sample, and a temperature constraint in line with the most constraining X-ray measurements, but less constraining than those derived from ultraviolet emission \citep{guillot+19,abramkin+21,abramkin+22, kuiper+26}.  The temperature constraint is perhaps unsurprising for such an old pulsar given the context above, but regardless can constrain mechanisms for late-time polar-cap heating models.

\section{Conclusions}
\label{sec:conclusions}

We have outlined the discovery of \psr{} by CHAMPSS, follow-up timing with CHIME/Pulsar, radio imaging with the VLA and from existing LoTSS survey, and X-ray follow-up with \textit{Chandra}.  At discovery, the physical nature of \psr{} was unclear -- was this the first radio-detected XINS (where low radio luminosity may indicate an inactive magnetosphere and thermal emission), or an apparent low-luminosity radio pulsar?  With the \textit{Chandra} X-ray non-detection, and with roughly a year of timing it appears to be the latter: an old and cold pulsar, seen in radio only due to its extreme proximity.

The detection of such a low DM source is heartening for future pulsar surveys, particularly those which can afford to search off the Galactic plane, and those at low observing frequencies which can distinguish nearby pulsars from DM=0 RFI signals. 
Current surveys such as the Southern-sky MWA Rapid Two-metre (SMART \citealt{bhat+23_mwasmart}) survey, as well as the planned SKA-Low full-sky search \citep{keane+25_skapulsarsearch}, will be sensitive to such sources, while searching the complementary southern sky.

The luminosity arguments throughout rely on the DM-derived distance.  A properly measured distance through VLBI parallax will turn these into robust physical quantities. Additionally, it will make its location within the Local Bubble certain, and provide another probe of the electron content within. Scintillation measurements could map electron density fluctuations (e.g. \citealt{reardon+25, ocker+24}).  However, both of these ideas are difficult with current facilities, hindered by the source's low flux density.

Continued timing will reveal the source's $\dot{P}$, or constrain it to below the pulsar death line within $\sim 5\,$years, assuming the $\dot{P}$ measurement improves with $t^2$.  While typically infeasible for isolated pulsars, the low intrinsic $\dot{P}$ means we may quite soon be able to measure an induced $\dot{P}$ due to the pulsar's transverse motion, i.e. the Shklovskii effect \citep{shklovskii70}, and constrain the pulsar's distance that way.

Deeper observations of soft X-rays or ultraviolet emission will possibly lead to a detection, or at least provide more stringent limits on the source temperature.  If the source is emitting purely thermally, then it will provide more insight into neutron star cooling at long timescales and magnetic heating processes.

\section*{Acknowledgements}
We thank Paul Demorest for help creating the VLA observation strategy, and for sharing code for gated imaging. We thank Raphael Baer-Way for assistance with RFI excision and image cleaning in our VLA data. 

We acknowledge that CHIME is located on the traditional, ancestral, and unceded territory of the Syilx/Okanagan people. We are grateful to the staff of the Dominion Radio Astrophysical Observatory, which is operated by the National Research Council of Canada.  

CHIME is funded by a grant from the Canada Foundation for Innovation (CFI) 2012 Leading Edge Fund (Project 31170) and by contributions from the provinces of British Columbia, Qu\'{e}bec and Ontario. The CHIME/FRB Project, which enabled development in common with the CHIME/Pulsar instrument, is funded by a grant from the CFI 2015 Innovation Fund (Project 33213) and by contributions from the provinces of British Columbia and Qu\'{e}bec, and by the Dunlap Institute for Astronomy and Astrophysics at the University of Toronto. Additional support was provided by the Canadian Institute for Advanced Research (CIFAR), McGill University and the McGill Space Institute thanks to the Trottier Family Foundation, and the University of British Columbia. The CHIME/Pulsar instrument hardware was funded by NSERC RTI-1 grant EQPEQ 458893-2014.

CHAMPSS acknowledges funding from the Canadian Initiative for Radio Astronomy Data Analysis (CIRADA).
CIRADA is funded by a grant from the Canada Foundation for Innovation 2017 Innovation Fund (Project 35999) and by the Provinces of Ontario, British Columbia, Alberta, Manitoba and Quebec, in collaboration with the National Research Council of Canada, the US National Radio Astronomy Observatory and Australia’s Commonwealth Scientific and Industrial Research Organisation. 
This research was enabled in part by support provided by Calcul Québec, the BC Digital Research Infrastructure Group, and the Digital Research Alliance of Canada (alliancecan.ca).
This work was supported in part by a Canada Excellence Research Chair in Transient Astrophysics (CERC-2022-00009).

The scientific results reported in this article are based in part on observations made by the Chandra X-ray Observatory through Director's Discretionary Time (ObsID 32251). We thank the Chandra X-ray Center (CXC) Director and staff for approving and scheduling these Director's Discretionary Time observations.
The scientific results reported in this article are based in part on observations made with the Karl G. Jansky Very Large Array (VLA) through Director's Discretionary Time (project code 26A-613). The National Radio Astronomy Observatory is a facility of the U.S. National Science Foundation operated under cooperative agreement by Associated Universities, Inc. We thank the NRAO Director and VLA scheduling staff for approving and executing these Director's Discretionary Time observations.
LOFAR data products were provided by the LOFAR Surveys Key Science project (LSKSP; https://lofar-surveys.org/) and were derived from observations with the International LOFAR Telescope (ILT). LOFAR (van Haarlem et al. 2013) is the Low Frequency Array, designed and constructed by ASTRON. It has observing, data processing, and data storage facilities in several countries, which are owned by various parties (each with their own funding sources), and which are collectively operated by the LOFAR ERIC under a joint scientific policy. The efforts of the LSKSP have benefited from funding from the European Research Council, NOVA, NWO, CNRS-INSU, the SURF Co-operative, the UK Science and Technology Funding Council and the Jülich Supercomputing Centre.

A.C. is supported by a UBC Four Year Fellowship and a Li Tze Fong Memorial Fellowship.
A.M.C. is a Banting Postdoctoral Researcher
E.F. is supported by the National Science Foundation under grant AST-2407399.
V.M.K. holds the Lorne Trottier Chair in Astrophysics \& Cosmology, a Distinguished James McGill Professorship, and receives support from an NSERC Discovery grant (RGPIN 228738-13).
M.N. is a Fonds de Recherche du Quebec - Nature et Technologies (FRQNT) postdoctoral fellow
A.B.P.~acknowledges support by NASA through the NASA Hubble Fellowship grant \mbox{HST-HF2-51584.001-A} awarded by the Space Telescope Science Institute, which is operated by the Association of Universities for Research in Astronomy, Inc., under NASA contract \mbox{NAS5-26555}. A.B.P.~also acknowledges prior support from a Banting Fellowship, a McGill Space Institute~(MSI) Fellowship, and a Fonds de Recherche du \mbox{Qu\'ebec -- Nature} et Technologies~(FRQNT) Postdoctoral Fellowship.
The National Radio Astronomy Observatory is a facility of the National Science Foundation operated under cooperative agreement by Associated Universities, Inc. S.M.R. is a CIFAR Fellow and is supported by the NSF Physics Frontiers Center award 2020265 and NSF award 2607948.
Pulsar research at UBC is funded by an NSERC Discovery Grant and by the Canadian Institute for Advanced Research.
%



\bibliography{biblio}

@ARTICLE{pelgrims+20,
       author = {{Pelgrims}, V. and {Ferri{\`e}re}, K. and {Boulanger}, F. and {Lallement}, R. and {Montier}, L.},
        title = "{Modeling the magnetized Local Bubble from dust data}",
      journal = {AAP},
         year = 2020,
        month = apr,
       volume = {636},
          eid = {A17},
        pages = {A17},
          doi = {10.1051/0004-6361/201937157},
archivePrefix = {arXiv},
       eprint = {1911.09691},
 primaryClass = {astro-ph.GA},
       adsurl = {https://ui.adsabs.harvard.edu/abs/2020A&A...636A..17P}
}

@ARTICLE{champss_overview,
       author = {{Andrade} and others},
        title = "{CHIME All-sky Multiday Pulsar Stacking Search (CHAMPSS): System Overview and First Discoveries}",
      journal = {ApJ},
         year = 2025,
        month = sep,
       volume = {990},
       number = {1},
          eid = {50},
        pages = {50},
          doi = {10.3847/1538-4357/adeb51},
archivePrefix = {arXiv},
       eprint = {2504.16293},
 primaryClass = {astro-ph.HE},
       adsurl = {https://ui.adsabs.harvard.edu/abs/2025ApJ...990...50A}
}

@ARTICLE{pavlov+09,
       author = {{Pavlov}, G.~G. and {Kargaltsev}, O. and {Wong}, J.~A. and {Garmire}, G.~P.},
        title = "{Detection of X-Ray Emission from the Very Old Pulsar J0108-1431}",
      journal = {ApJ},
         year = 2009,
        month = jan,
       volume = {691},
       number = {1},
        pages = {458-464},
          doi = {10.1088/0004-637X/691/1/458},
archivePrefix = {arXiv},
       eprint = {0803.0761},
 primaryClass = {astro-ph},
       adsurl = {https://ui.adsabs.harvard.edu/abs/2009ApJ...691..458P}
}

@ARTICLE{tiengo+11,
       author = {{Tiengo}, A. and {Mignani}, R.~P. and {de Luca}, A. and {Esposito}, P. and {Pellizzoni}, A. and {Mereghetti}, S.},
        title = "{X-ray and optical observations of the closest isolated radio pulsar}",
      journal = {MNRAS},
         year = 2011,
        month = mar,
       volume = {412},
       number = {1},
        pages = {L73-L77},
          doi = {10.1111/j.1745-3933.2011.01009.x},
archivePrefix = {arXiv},
       eprint = {1101.5100},
 primaryClass = {astro-ph.HE},
       adsurl = {https://ui.adsabs.harvard.edu/abs/2011MNRAS.412L..73T}
}

@ARTICLE{zavlin+04,
       author = {{Zavlin}, Vyacheslav E. and {Pavlov}, George G.},
        title = "{X-Ray Emission from the Old Pulsar B0950+08}",
      journal = {ApJ},
         year = 2004,
        month = nov,
       volume = {616},
       number = {1},
        pages = {452-462},
          doi = {10.1086/424894},
archivePrefix = {arXiv},
       eprint = {astro-ph/0405212},
 primaryClass = {astro-ph},
       adsurl = {https://ui.adsabs.harvard.edu/abs/2004ApJ...616..452Z}
}

@ARTICLE{ne2025,
       author = {{Ocker}, Stella Koch and {Cordes}, James M.},
        title = "{NE2025: An Updated Electron Density Model for the Galactic Interstellar Medium}",
      journal = {\apj},
         year = 2026,
        month = may,
       volume = {1002},
       number = {1},
          eid = {3},
        pages = {3},
          doi = {10.3847/1538-4357/ae5825},
archivePrefix = {arXiv},
       eprint = {2602.11838},
 primaryClass = {astro-ph.GA},
       adsurl = {https://ui.adsabs.harvard.edu/abs/2026ApJ..1002....3O}
}

@ARTICLE{ymw16,
       author = {{Yao}, J.~M. and {Manchester}, R.~N. and {Wang}, N.},
        title = "{A New Electron-density Model for Estimation of Pulsar and FRB Distances}",
      journal = {ApJ},
         year = 2017,
        month = jan,
       volume = {835},
       number = {1},
          eid = {29},
        pages = {29},
          doi = {10.3847/1538-4357/835/1/29},
archivePrefix = {arXiv},
       eprint = {1610.09448},
 primaryClass = {astro-ph.GA},
       adsurl = {https://ui.adsabs.harvard.edu/abs/2017ApJ...835...29Y}
}

@ARTICLE{chimefrb18,
       author = {{CHIME/FRB Collaboration} and others},
        title = "{The CHIME Fast Radio Burst Project: System Overview}",
      journal = {ApJ},
         year = 2018,
        month = aug,
       volume = {863},
       number = {1},
          eid = {48},
        pages = {48},
          doi = {10.3847/1538-4357/aad188},
archivePrefix = {arXiv},
       eprint = {1803.11235},
 primaryClass = {astro-ph.IM},
       adsurl = {https://ui.adsabs.harvard.edu/abs/2018ApJ...863...48C}
}

@ARTICLE{atnf,
       author = {{Manchester}, R.~N. and {Hobbs}, G.~B. and {Teoh}, A. and {Hobbs}, M.},
        title = "{The Australia Telescope National Facility Pulsar Catalogue}",
      journal = {AJ},
         year = 2005,
        month = apr,
       volume = {129},
       number = {4},
        pages = {1993-2006},
          doi = {10.1086/428488},
archivePrefix = {arXiv},
       eprint = {astro-ph/0412641},
 primaryClass = {astro-ph},
       adsurl = {https://ui.adsabs.harvard.edu/abs/2005AJ....129.1993M}
}

@ARTICLE{becker+06,
       author = {{Becker}, Werner and others},
        title = "{A Multiwavelength Study of the Pulsar PSR B1929+10 and Its X-Ray Trail}",
      journal = {ApJ},
         year = 2006,
        month = jul,
       volume = {645},
       number = {2},
        pages = {1421-1435},
          doi = {10.1086/504458},
archivePrefix = {arXiv},
       eprint = {astro-ph/0506545},
 primaryClass = {astro-ph},
       adsurl = {https://ui.adsabs.harvard.edu/abs/2006ApJ...645.1421B}
}

@ARTICLE{bogdanov+24,
       author = {{Bogdanov}, Slavko and {Ho}, Wynn C.~G.},
        title = "{The ``Magnificent Seven'' X-Ray Isolated Neutron Stars Revisited. I. Improved Timing Solutions and Pulse Profile Analysis}",
      journal = {ApJ},
         year = 2024,
        month = jul,
       volume = {969},
       number = {1},
          eid = {53},
        pages = {53},
          doi = {10.3847/1538-4357/ad452b},
archivePrefix = {arXiv},
       eprint = {2407.00275},
 primaryClass = {astro-ph.HE},
       adsurl = {https://ui.adsabs.harvard.edu/abs/2024ApJ...969...53B}
}

@ARTICLE{shklovskii70,
       author = {{Shklovskii}, I.~S.},
        title = "{Possible Causes of the Secular Increase in Pulsar Periods.}",
      journal = {\sovast},
         year = 1970,
        month = feb,
       volume = {13},
        pages = {562},
       adsurl = {https://ui.adsabs.harvard.edu/abs/1970SvA....13..562S}
}

@ARTICLE{chime_pulsar,
       author = {{CHIME/Pulsar Collaboration} and {Amiri}, M. and {Bandura}, K.~M. and {Boyle}, P.~J. and {Brar}, C. and {Cliche}, J.-F. and {Crowter}, K. and {Cubranic}, D. and {Demorest}, P.~B. and {Denman}, N.~T. and {Dobbs}, M. and {Dong}, F.~Q. and {Fandino}, M. and {Fonseca}, E. and {Good}, D.~C. and {Halpern}, M. and {Hill}, A.~S. and {H{\"o}fer}, C. and {Kaspi}, V.~M. and {Landecker}, T.~L. and {Leung}, C. and {Lin}, H.-H. and {Luo}, J. and {Masui}, K.~W. and {McKee}, J.~W. and {Mena-Parra}, J. and {Meyers}, B.~W. and {Michilli}, D. and {Naidu}, A. and {Newburgh}, L. and {Ng}, C. and {Patel}, C. and {Pinsonneault-Marotte}, T. and {Ransom}, S.~M. and {Renard}, A. and {Scholz}, P. and {Shaw}, J.~R. and {Sikora}, A.~E. and {Stairs}, I.~H. and {Tan}, C.~M. and {Tendulkar}, S.~P. and {Tretyakov}, I. and {Vanderlinde}, K. and {Wang}, H. and {Wang}, X.},
        title = "{The CHIME Pulsar Project: System Overview}",
      journal = {\apjs},
         year = 2021,
        month = jul,
       volume = {255},
       number = {1},
          eid = {5},
        pages = {5},
          doi = {10.3847/1538-4365/abfdcb},
archivePrefix = {arXiv},
       eprint = {2008.05681},
 primaryClass = {astro-ph.IM},
       adsurl = {https://ui.adsabs.harvard.edu/abs/2021ApJS..255....5C}
}

@article{keane+25_skapulsarsearch,
  author = {{Keane}, Evan F. and {Graber}, Vanessa and {Levin}, Lina and {Tan}, Chia Min and {Johnson}, Owen A. and {Ng}, Cherry and {Pardo-Araujo}, Celsa and {Ronchi}, Michele and {Vohl}, Dany and {Xue}, Mengyao},
  title = {{A Square Kilometre Array Pulsar Census}},
  journal = {The Open Journal of Astrophysics},
  year = {2025},
  month = dec,
  volume = {8},
  pages = {54256},
  doi = {10.33232/001c.154256},
  archiveprefix = {arXiv},
  eprint = {2512.16153},
  primaryclass = {astro-ph.HE},
  adsurl = {https://ui.adsabs.harvard.edu/abs/2025OJAp....854256K},
}

@article{reardon+25,
  author = {{Reardon}, Daniel J. and {Main}, Robert and {Ocker}, Stella Koch and {Shannon}, Ryan M. and {Bailes}, Matthew and {Camilo}, Fernando and {Geyer}, Marisa and {Jameson}, Andrew and {Kramer}, Michael and {Parthasarathy}, Aditya and {Spiewak}, Ren{\'e}e and {van Straten}, Willem and {Venkatraman Krishnan}, Vivek},
  title = {{Bow shock and Local Bubble plasma unveiled by the scintillating millisecond pulsar J0437‒4715}},
  journal = {Nature Astronomy},
  year = {2025},
  month = jul,
  volume = {9},
  pages = {1053-1063},
  doi = {10.1038/s41550-025-02534-6},
  archiveprefix = {arXiv},
  eprint = {2410.21390},
  primaryclass = {astro-ph.HE},
  adsurl = {https://ui.adsabs.harvard.edu/abs/2025NatAs...9.1053R},
}

@article{ocker+24,
  author = {{Ocker}, Stella Koch and {Cordes}, James M. and {Chatterjee}, Shami and {Stinebring}, Daniel R. and {Dolch}, Timothy and {Giannakopoulos}, Christos and {Pelgrims}, Vincent and {McKee}, James W. and {Reardon}, Daniel J.},
  title = {{Pulsar scintillation through thick and thin: bow shocks, bubbles, and the broader interstellar medium}},
  journal = {\mnras},
  year = {2024},
  month = jan,
  volume = {527},
  number = {3},
  pages = {7568-7587},
  doi = {10.1093/mnras/stad3683},
  archiveprefix = {arXiv},
  eprint = {2309.13809},
  primaryclass = {astro-ph.HE},
  adsurl = {https://ui.adsabs.harvard.edu/abs/2024MNRAS.527.7568O},
}

@article{bhat+23_mwasmart,
  author = {{Bhat}, N.~D.~R. and {Swainston}, N.~A. and {McSweeney}, S.~J. and {Xue}, M. and {Meyers}, B.~W. and {Kudale}, S. and {Dai}, S. and {Tremblay}, S.~E. and {van Straten}, W. and {Shannon}, R.~M. and {Smith}, K.~R. and {Sokolowski}, M. and {Ord}, S.~M. and {Sleap}, G. and {Williams}, A. and {Hancock}, P.~J. and {Lange}, R. and {Tocknell}, J. and {Johnston-Hollitt}, M. and {Kaplan}, D.~L. and {Tingay}, S.~J. and {Walker}, M.},
  title = {{The Southern-sky MWA Rapid Two-metre (SMART) pulsar survey{\textemdash}I. Survey design and processing pipeline}},
  journal = {\pasa},
  year = {2023},
  month = may,
  volume = {40},
  eid = {e021},
  pages = {e021},
  doi = {10.1017/pasa.2023.17},
  archiveprefix = {arXiv},
  eprint = {2302.11911},
  primaryclass = {astro-ph.HE},
  adsurl = {https://ui.adsabs.harvard.edu/abs/2023PASA...40...21B},
}

@article{manchester+01_parkesmultibeam,
  author = {{Manchester}, R.~N. and {Lyne}, A.~G. and {Camilo}, F. and {Bell}, J.~F. and {Kaspi}, V.~M. and {D'Amico}, N. and {McKay}, N.~P.~F. and {Crawford}, F. and {Stairs}, I.~H. and {Possenti}, A. and {Kramer}, M. and {Sheppard}, D.~C.},
  title = {{The Parkes multi-beam pulsar survey - I. Observing and data analysis systems, discovery and timing of 100 pulsars}},
  journal = {\mnras},
  year = {2001},
  month = nov,
  volume = {328},
  number = {1},
  pages = {17-35},
  doi = {10.1046/j.1365-8711.2001.04751.x},
  archiveprefix = {arXiv},
  eprint = {astro-ph/0106522},
  primaryclass = {astro-ph},
  adsurl = {https://ui.adsabs.harvard.edu/abs/2001MNRAS.328...17M},
}

@article{han+21_GPPSdesign,
  author = {{Han}, J.~L. and {Wang}, Chen and {Wang}, P.~F. and {Wang}, Tao and {Zhou}, D.~J. and {Sun}, Jing-Hai and {Yan}, Yi and {Su}, Wei-Qi and {Jing}, Wei-Cong and {Chen}, Xue and {Gao}, X.~Y. and {Hou}, Li-Gang and {Xu}, Jun and {Lee}, K.~J. and {Wang}, Na and {Jiang}, Peng and {Xu}, Ren-Xin and {Yan}, Jun and {Gan}, Heng-Qian and {Guan}, Xin and {Huang}, Wen-Jun and {Jiang}, Jin-Chen and {Li}, Hui and {Men}, Yun-Peng and {Sun}, Chun and {Wang}, Bo-Jun and {Wang}, H.~G. and {Wang}, Shuang-Qiang and {Xie}, Jin-Tao and {Xu}, Heng and {Yao}, Rui and {You}, Xiao-Peng and {Yu}, D.~J. and {Yuan}, Jian-Ping and {Yuen}, Rai and {Zhang}, Chun-Feng and {Zhu}, Yan},
  title = {{The FAST Galactic Plane Pulsar Snapshot survey: I. Project design and pulsar discoveries}},
  journal = {Research in Astronomy and Astrophysics},
  year = {2021},
  month = jun,
  volume = {21},
  number = {5},
  eid = {107},
  pages = {107},
  doi = {10.1088/1674-4527/21/5/107},
  archiveprefix = {arXiv},
  eprint = {2105.08460},
  primaryclass = {astro-ph.HE},
  adsurl = {https://ui.adsabs.harvard.edu/abs/2021RAA....21..107H},
}

@article{padmanabh+23_MMGPS,
  author = {{Padmanabh}, P.~V. and {Barr}, E.~D. and {Sridhar}, S.~S. and {Rugel}, M.~R. and {Damas-Segovia}, A. and {Jacob}, A.~M. and {Balakrishnan}, V. and {Berezina}, M. and {Bernadich}, M.~C. and {Brunthaler}, A. and {Champion}, D.~J. and {Freire}, P.~C.~C. and {Khan}, S. and {Kl{\"o}ckner}, H.-R. and {Kramer}, M. and {Ma}, Y.~K. and {Mao}, S.~A. and {Men}, Y.~P. and {Menten}, K.~M. and {Sengupta}, S. and {Venkatraman Krishnan}, V. and {Wucknitz}, O. and {Wyrowski}, F. and {Bezuidenhout}, M.~C. and {Buchner}, S. and {Burgay}, M. and {Chen}, W. and {Clark}, C.~J. and {K{\"u}nkel}, L. and {Nieder}, L. and {Stappers}, B. and {Legodi}, L.~S. and {Nyamai}, M.~M.},
  title = {{The MPIfR-MeerKAT Galactic Plane Survey - I. System set-up and early results}},
  journal = {\mnras},
  year = {2023},
  month = sep,
  volume = {524},
  number = {1},
  pages = {1291-1315},
  doi = {10.1093/mnras/stad1900},
  archiveprefix = {arXiv},
  eprint = {2303.09231},
  primaryclass = {astro-ph.HE},
  adsurl = {https://ui.adsabs.harvard.edu/abs/2023MNRAS.524.1291P},
}

@ARTICLE{yakovlev+04,
       author = {{Yakovlev}, D.~G. and {Pethick}, C.~J.},
        title = "{Neutron Star Cooling}",
      journal = {\araa},
         year = 2004,
        month = sep,
       volume = {42},
       number = {1},
        pages = {169-210},
          doi = {10.1146/annurev.astro.42.053102.134013},
archivePrefix = {arXiv},
       eprint = {astro-ph/0402143},
 primaryClass = {astro-ph},
       adsurl = {https://ui.adsabs.harvard.edu/abs/2004ARA&A..42..169Y}
}

@ARTICLE{shimwell+26_lotss,
       author = {{Shimwell}, T.~W. and {Hardcastle}, M.~J. and {Tasse}, C. and {Drabent}, A. and {Botteon}, A. and {Williams}, W.~L. and {Best}, P.~N. and {R{\"o}ttgering}, H.~J.~A. and {Br{\"u}ggen}, M. and {Brunetti}, G. and {Callingham}, J.~R. and {Chy{\.z}y}, K.~T. and {Conway}, J.~E. and {De Gasperin}, F. and {Haverkorn}, M. and {Horellou}, C. and {Jackson}, N. and {Miley}, G.~K. and {Morabito}, L.~K. and {Morganti}, R. and {O'Sullivan}, S.~P. and {Schwarz}, D.~J. and {Smith}, D.~J.~B. and {van Weeren}, R.~J. and {Vedantham}, H.~K. and {White}, G.~J. and {Ahmadi}, A. and {Alegre}, L. and {Arias}, M. and {Asabere}, B. and {Bahr-Kalus}, B. and {Barkus}, B. and {Bilicki}, M. and {B{\"o}hme}, L. and {Brentjens}, M. and {Brienza}, M. and {Bomans}, D.~J. and {Bonafede}, A. and {Bonato}, M. and {Bonnassieux}, E. and {Boxelaar}, J.~M. and {Camera}, S. and {Cassano}, R. and {Chilufya}, J. and {Cianfaglione}, M. and {Croston}, J.~H. and {Cuciti}, V. and {Dabhade}, P. and {De Rubeis}, E. and {de Jong}, J.~M.~G.~H.~J. and {Dallacasa}, D. and {Dettmar}, R.~J. and {Duncan}, K.~J. and {Di Gennaro}, G. and {Edler}, H.~W. and {Groeneveld}, C. and {G{\"u}rkan}, G. and {Hajduk}, M. and {Hale}, C.~L. and {Heesen}, V. and {Hoang}, D.~N. and {Hoeft}, M. and {Holties}, H. and {Horton}, M.~A. and {Iacobelli}, M. and {Jamrozy}, M. and {Jarvis}, M.~J. and {Jelic}, V. and {Kadler}, M. and {Kondapally}, R. and {Kunert-Bajraszewska}, M. and {Loose}, M. and {Magliocchetti}, M. and {Ma{\l}ek}, K. and {Manzano}, C. and {McKean}, J.~P. and {Mevius}, M. and {Mingo}, B. and {Miskolczi}, A. and {Misra}, A. and {Mold{\'o}n}, J. and {Nair}, D.~G. and {Nakoneczny}, S.~J. and {Orru}, E. and {Pashapour-Ahmadabadi}, M. and {Pasini}, T. and {Petley}, J. and {Pierce}, J.~C.~S. and {Prandoni}, I. and {Rafferty}, D. and {Rajpurohit}, K. and {Riseley}, C.~J. and {Roberts}, I.~D. and {Sethi}, S. and {Shulevski}, A. and {Stein}, M. and {Stuardi}, C. and {Sweijen}, F. and {ter Veen}, S. and {Timmerman}, R. and {Vaccari}, M. and {Wijnholds}, S.},
        title = "{The LOFAR Two-metre Sky Survey: VII. Third Data Release}",
      journal = {\aap},
         year = 2026,
        month = mar,
       volume = {707},
          eid = {A198},
        pages = {A198},
          doi = {10.1051/0004-6361/202557749},
archivePrefix = {arXiv},
       eprint = {2602.15949},
 primaryClass = {astro-ph.GA},
       adsurl = {https://ui.adsabs.harvard.edu/abs/2026A&A...707A.198S}
}

@ARTICLE{deller+09,
       author = {{Deller}, A.~T. and {Tingay}, S.~J. and {Bailes}, M. and {Reynolds}, J.~E.},
        title = "{Precision Southern Hemisphere VLBI Pulsar Astrometry. II. Measurement of Seven Parallaxes}",
      journal = {\apj},
         year = 2009,
        month = aug,
       volume = {701},
       number = {2},
        pages = {1243-1257},
          doi = {10.1088/0004-637X/701/2/1243},
archivePrefix = {arXiv},
       eprint = {0906.3897},
 primaryClass = {astro-ph.SR},
       adsurl = {https://ui.adsabs.harvard.edu/abs/2009ApJ...701.1243D}
}

@ARTICLE{tauris+94,
       author = {{Tauris}, T.~M. and {Nicastro}, L. and {Johnston}, S. and {Manchester}, R.~N. and {Bailes}, M. and {Lyne}, A.~G. and {Glowacki}, J. and {Lorimer}, D.~R. and {D'Amico}, N.},
        title = "{Discovery of PSR J0108-1431: The Closest Known Neutron Star?}",
      journal = {\apjl},
         year = 1994,
        month = jun,
       volume = {428},
        pages = {L53},
          doi = {10.1086/187391},
       adsurl = {https://ui.adsabs.harvard.edu/abs/1994ApJ...428L..53T}
}

@ARTICLE{olausen+13,
       author = {{Olausen}, S.~A. and {Zhu}, W.~W. and {Vogel}, J.~K. and {Kaspi}, V.~M. and {Lyne}, A.~G. and {Espinoza}, C.~M. and {Stappers}, B.~W. and {Manchester}, R.~N. and {McLaughlin}, M.~A.},
        title = "{X-Ray Observations of High-B Radio Pulsars}",
      journal = {\apj},
         year = 2013,
        month = feb,
       volume = {764},
       number = {1},
          eid = {1},
        pages = {1},
          doi = {10.1088/0004-637X/764/1/1},
archivePrefix = {arXiv},
       eprint = {1211.5387},
 primaryClass = {astro-ph.HE},
       adsurl = {https://ui.adsabs.harvard.edu/abs/2013ApJ...764....1O}
}

@ARTICLE{lp01,
       author = {{Lattimer}, J.~M. and {Prakash}, M.},
        title = "{Neutron Star Structure and the Equation of State}",
      journal = {\apj},
         year = 2001,
        month = mar,
       volume = {550},
       number = {1},
        pages = {426-442},
          doi = {10.1086/319702},
archivePrefix = {arXiv},
       eprint = {astro-ph/0002232},
 primaryClass = {astro-ph},
       adsurl = {https://ui.adsabs.harvard.edu/abs/2001ApJ...550..426L}
}

@ARTICLE{lpp+91,
       author = {{Lattimer}, James M. and {Pethick}, C.~J. and {Prakash}, Madappa and {Haensel}, Pawel},
        title = "{Direct URCA process in neutron stars}",
      journal = {\prl},
         year = 1991,
        month = may,
       volume = {66},
       number = {21},
        pages = {2701-2704},
          doi = {10.1103/PhysRevLett.66.2701},
       adsurl = {https://ui.adsabs.harvard.edu/abs/1991PhRvL..66.2701L}
}

@ARTICLE{pmg09,
       author = {{Pons}, J.~A. and {Miralles}, J.~A. and {Geppert}, U.},
        title = "{Magneto-thermal evolution of neutron stars}",
      journal = {\aap},
         year = 2009,
        month = mar,
       volume = {496},
       number = {1},
        pages = {207-216},
          doi = {10.1051/0004-6361:200811229},
archivePrefix = {arXiv},
       eprint = {0812.3018},
 primaryClass = {astro-ph},
       adsurl = {https://ui.adsabs.harvard.edu/abs/2009A&A...496..207P}
}

@ARTICLE{hm02,
       author = {{Harding}, Alice K. and {Muslimov}, Alexander G.},
        title = "{Pulsar Polar Cap Heating and Surface Thermal X-Ray Emission. II. Inverse Compton Radiation Pair Fronts}",
      journal = {\apj},
         year = 2002,
        month = apr,
       volume = {568},
       number = {2},
        pages = {862-877},
          doi = {10.1086/338985},
archivePrefix = {arXiv},
       eprint = {astro-ph/0112392},
 primaryClass = {astro-ph},
       adsurl = {https://ui.adsabs.harvard.edu/abs/2002ApJ...568..862H}
}

@ARTICLE{hmz02,
       author = {{Harding}, Alice K. and {Muslimov}, Alexander G. and {Zhang}, Bing},
        title = "{Regimes of Pulsar Pair Formation and Particle Energetics}",
      journal = {\apj},
         year = 2002,
        month = sep,
       volume = {576},
       number = {1},
        pages = {366-375},
          doi = {10.1086/341633},
archivePrefix = {arXiv},
       eprint = {astro-ph/0205077},
 primaryClass = {astro-ph},
       adsurl = {https://ui.adsabs.harvard.edu/abs/2002ApJ...576..366H}
}

@ARTICLE{cr93,
       author = {{Chen}, Kaiyou and {Ruderman}, Malvin},
        title = "{Pulsar Death Lines and Death Valley}",
      journal = {\apj},
         year = 1993,
        month = jan,
       volume = {402},
        pages = {264},
          doi = {10.1086/172129},
       adsurl = {https://ui.adsabs.harvard.edu/abs/1993ApJ...402..264C}
}

@phdthesis{Dong_2024, series={Electronic Theses and Dissertations (ETDs) 2008+}, title={A study of sporadic pulsars and radio transients with the CHIME telescope}, url={https://open.library.ubc.ca/collections/ubctheses/24/items/1.0445624}, DOI={http://dx.doi.org/10.14288/1.0445624}, school={University of British Columbia}, author={Dong, Fengqiu}, year={2024}, collection={Electronic Theses and Dissertations (ETDs) 2008+}}

@ARTICLE{zhang+00,
       author = {{Zhang}, Bing and {Harding}, Alice K. and {Muslimov}, Alexander G.},
        title = "{Radio Pulsar Death Line Revisited: Is PSR J2144-3933 Anomalous?}",
      journal = {\apjl},
         year = 2000,
        month = mar,
       volume = {531},
       number = {2},
        pages = {L135-L138},
          doi = {10.1086/312542},
archivePrefix = {arXiv},
       eprint = {astro-ph/0001341},
 primaryClass = {astro-ph},
       adsurl = {https://scixplorer.org/abs/2000ApJ...531L.135Z}
}

@ARTICLE{dockey+lockman90,
       author = {{Dickey}, John M. and {Lockman}, Felix J.},
        title = "{H I in the galaxy.}",
      journal = {\araa},
         year = 1990,
        month = jan,
       volume = {28},
        pages = {215-261},
          doi = {10.1146/annurev.aa.28.090190.001243},
       adsurl = {https://scixplorer.org/abs/1990ARA&A..28..215D}
}

@ARTICLE{kuiper+26,
       author = {{Kuiper}, Dirk and {Anna-Thomas}, Reshma and {Bassa}, Cees and {Duncan}, Ruby and {Gordon}, Alexa and {Hessels}, Jason and {Nath Pandey}, Vishambhar and {Pastor-Marazuela}, In{\'e}s and {Pleunis}, Ziggy and {Ranguin}, Sylvain and et al.},
        title = "{A LOFAR/EuroFlash View of the 41-s PSR J0311+1402}",
      journal = {arXiv e-prints},
         year = 2026,
        month = dec,
          eid = {arXiv:2612.02717},
        pages = {arXiv:2612.02717},
          doi = {10.48550/arXiv.2612.02717},
archivePrefix = {arXiv},
       eprint = {2612.02717},
 primaryClass = {astro-ph.HE},
       adsurl = {https://scixplorer.org/abs/2026arXiv261202717K}
}

@article{chime-overview,
  author = {{CHIME Collaboration} and {Amiri}, Mandana and {Bandura}, Kevin and {Boskovic}, Anja and {Chen}, Tianyue and {Cliche}, Jean-Fran{\c{c}}ois and {Deng}, Meiling and {Denman}, Nolan and {Dobbs}, Matt and {Fandino}, Mateus and {Foreman}, Simon and {Halpern}, Mark and {Hanna}, David and {Hill}, Alex S. and {Hinshaw}, Gary and {H{\"o}fer}, Carolin and {Kania}, Joseph and {Klages}, Peter and {Landecker}, T.~L. and {MacEachern}, Joshua and {Masui}, Kiyoshi and {Mena-Parra}, Juan and {Milutinovic}, Nikola and {Mirhosseini}, Arash and {Newburgh}, Laura and {Nitsche}, Rick and {Ordog}, Anna and {Pen}, Ue-Li and {Pinsonneault-Marotte}, Tristan and {Polzin}, Ava and {Reda}, Alex and {Renard}, Andre and {Shaw}, J. Richard and {Siegel}, Seth R. and {Singh}, Saurabh and {Smegal}, Rick and {Tretyakov}, Ian and {van Gassen}, Kwinten and {Vanderlinde}, Keith and {Wang}, Haochen and {Wiebe}, Donald V. and {Willis}, James S. and {Wulf}, Dallas},
  title = {{An Overview of CHIME, the Canadian Hydrogen Intensity Mapping Experiment}},
  journal = {\apjs},
  year = {2022},
  month = aug,
  volume = {261},
  number = {2},
  eid = {29},
  pages = {29},
  doi = {10.3847/1538-4365/ac6fd9},
  archiveprefix = {arXiv},
  eprint = {2201.07869},
  primaryclass = {astro-ph.IM},
  adsurl = {https://ui.adsabs.harvard.edu/abs/2022ApJS..261...29C},
}

@article{posselt+23_TPAcensus,
  author = {{Posselt}, B. and {Karastergiou}, A. and {Johnston}, S. and {Parthasarathy}, A. and {Oswald}, L.~S. and {Main}, R.~A. and {Basu}, A. and {Keith}, M.~J. and {Song}, X. and {Weltevrede}, P. and et al.},
  title = {{The Thousand Pulsar Array program on MeerKAT ─ IX. The time-averaged properties of the observed pulsar population}},
  journal = {\mnras},
  year = {2023},
  month = apr,
  volume = {520},
  number = {3},
  pages = {4582-4600},
  doi = {10.1093/mnras/stac3383},
  archiveprefix = {arXiv},
  eprint = {2211.11849},
  primaryclass = {astro-ph.HE},
  adsurl = {https://scixplorer.org/abs/2023MNRAS.520.4582P},
}

@article{wang+25_41spulsar,
  author = {{Wang}, Yuanming and {Uttarkar}, Pavan A. and {Shannon}, Ryan M. and {Lee}, Yu Wing Joshua and {Dobie}, Dougal and {Wang}, Ziteng and {Bannister}, Keith W. and {Caleb}, Manisha and {Deller}, Adam T. and {Glowacki}, Marcin and et al.},
  title = {{The Discovery of a 41 s Radio Pulsar PSR J0311+1402 with ASKAP}},
  journal = {\apjl},
  year = {2025},
  month = apr,
  volume = {982},
  number = {2},
  eid = {L53},
  pages = {L53},
  doi = {10.3847/2041-8213/adbe61},
  archiveprefix = {arXiv},
  eprint = {2503.07936},
  primaryclass = {astro-ph.HE},
  adsurl = {https://scixplorer.org/abs/2025ApJ...982L..53W},
}

@ARTICLE{boese00_rosatpsf,
       author = {{Boese}, F.~G.},
        title = "{The ROSAT point spread functions and associates}",
      journal = {\aaps},
         year = 2000,
        month = feb,
       volume = {141},
        pages = {507-521},
          doi = {10.1051/aas:2000100},
       adsurl = {https://scixplorer.org/abs/2000A&AS..141..507B}
}

@ARTICLE{primini+14,
       author = {{Primini}, F.~A. and {Kashyap}, V.~L.},
        title = "{Determining X-Ray Source Intensity and Confidence Bounds in Crowded Fields}",
      journal = {\apj},
         year = 2014,
        month = nov,
       volume = {796},
       number = {1},
          eid = {24},
        pages = {24},
          doi = {10.1088/0004-637X/796/1/24},
archivePrefix = {arXiv},
       eprint = {1410.2564},
 primaryClass = {astro-ph.IM},
       adsurl = {https://scixplorer.org/abs/2014ApJ...796...24P}
}

@ARTICLE{laxaridis+09,
       author = {{Lazaridis}, K. and {Wex}, N. and {Jessner}, A. and {Kramer}, M. and {Stappers}, B.~W. and {Janssen}, G.~H. and {Desvignes}, G. and {Purver}, M.~B. and {Cognard}, I. and {Theureau}, G. and et al.},
        title = "{Generic tests of the existence of the gravitational dipole radiation and the variation of the gravitational constant}",
      journal = {\mnras},
         year = 2009,
        month = dec,
       volume = {400},
       number = {2},
        pages = {805-814},
          doi = {10.1111/j.1365-2966.2009.15481.x},
archivePrefix = {arXiv},
       eprint = {0908.0285},
 primaryClass = {astro-ph.GA},
       adsurl = {https://scixplorer.org/abs/2009MNRAS.400..805L}
}

@ARTICLE{merloni+24_erosita,
       author = {{Merloni}, A. and {Lamer}, G. and {Liu}, T. and {Ramos-Ceja}, M.~E. and {Brunner}, H. and {Bulbul}, E. and {Dennerl}, K. and {Doroshenko}, V. and {Freyberg}, M.~J. and {Friedrich}, S. and et al.},
        title = "{The SRG/eROSITA all-sky survey. First X-ray catalogues and data release of the western Galactic hemisphere}",
      journal = {\aap},
         year = 2024,
        month = feb,
       volume = {682},
          eid = {A34},
        pages = {A34},
          doi = {10.1051/0004-6361/202347165},
archivePrefix = {arXiv},
       eprint = {2401.17274},
 primaryClass = {astro-ph.HE},
       adsurl = {https://scixplorer.org/abs/2024A&A...682A..34M}
}

@ARTICLE{rosat_allskysurvey,
       author = {{Voges}, W. and {Aschenbach}, B. and {Boller}, Th. and {Br{\"a}uninger}, H. and {Briel}, U. and {Burkert}, W. and {Dennerl}, K. and {Englhauser}, J. and {Gruber}, R. and {Haberl}, F. and et al.},
        title = "{The ROSAT all-sky survey bright source catalogue}",
      journal = {\aap},
         year = 1999,
        month = sep,
       volume = {349},
        pages = {389-405},
          doi = {10.48550/arXiv.astro-ph/9909315},
archivePrefix = {arXiv},
       eprint = {astro-ph/9909315},
 primaryClass = {astro-ph},
       adsurl = {https://scixplorer.org/abs/1999A&A...349..389V}
}

@ARTICLE{rea+24,
       author = {{Rea}, N. and {Hurley-Walker}, N. and {Pardo-Araujo}, C. and {Ronchi}, M. and {Graber}, V. and {Coti Zelati}, F. and {de Martino}, D. and {Bahramian}, A. and {McSweeney}, S.~J. and {Galvin}, T.~J. and et al.},
        title = "{Long-period Radio Pulsars: Population Study in the Neutron Star and White Dwarf Rotating Dipole Scenarios}",
      journal = {\apj},
         year = 2024,
        month = feb,
       volume = {961},
       number = {2},
          eid = {214},
        pages = {214},
          doi = {10.3847/1538-4357/ad165d},
archivePrefix = {arXiv},
       eprint = {2307.10351},
 primaryClass = {astro-ph.HE},
       adsurl = {https://scixplorer.org/abs/2024ApJ...961..214R}
}

@INPROCEEDINGS{Joye_2003,
       author = {{Joye}, W.~A. and {Mandel}, E.},
        title = "{New Features of SAOImage DS9}",
    booktitle = {Astronomical Data Analysis Software and Systems XII},
         year = 2003,
       editor = {{Payne}, H.~E. and {Jedrzejewski}, R.~I. and {Hook}, R.~N.},
       series = {Astronomical Society of the Pacific Conference Series},
       volume = {295},
        month = jan,
        pages = {489},
       adsurl = {https://scixplorer.org/abs/2003ASPC..295..489J}
}

@ARTICLE{Fruscione_2026,
       author = {{Fruscione}, Antonella and {Glotfelty}, Kenny and {Joye}, William and {McDowell}, Jonathan},
        title = "{SAOImageDS9: An Essential Tool for Astronomical Exploration}",
      journal = {\aj},
         year = 2026,
        month = aug,
       volume = {172},
       number = {2},
          eid = {116},
        pages = {116},
          doi = {10.3847/1538-3881/ae84c1},
archivePrefix = {arXiv},
       eprint = {2606.30897},
 primaryClass = {astro-ph.IM},
       adsurl = {https://scixplorer.org/abs/2026AJ....172..116F}
}

@ARTICLE{abramkin+22,
       author = {{Abramkin}, Vadim and {Pavlov}, George G. and {Shibanov}, Yuriy and {Kargaltsev}, Oleg},
        title = "{Thermal and Nonthermal Emission in the Optical-UV Spectrum of PSR B0950+08}",
      journal = {\apj},
         year = 2022,
        month = jan,
       volume = {924},
       number = {2},
          eid = {128},
        pages = {128},
          doi = {10.3847/1538-4357/ac3a6f},
archivePrefix = {arXiv},
       eprint = {2111.08801},
 primaryClass = {astro-ph.HE},
       adsurl = {https://scixplorer.org/abs/2022ApJ...924..128A}
}

@ARTICLE{abramkin+21,
       author = {{Abramkin}, Vadim and {Shibanov}, Yuriy and {Mignani}, Roberto P. and {Pavlov}, George G.},
        title = "{Hubble Space Telescope Observations of the Old Pulsar PSR J0108-1431}",
      journal = {\apj},
         year = 2021,
        month = apr,
       volume = {911},
       number = {1},
          eid = {1},
        pages = {1},
          doi = {10.3847/1538-4357/abe704},
archivePrefix = {arXiv},
       eprint = {2103.00332},
 primaryClass = {astro-ph.HE},
       adsurl = {https://scixplorer.org/abs/2021ApJ...911....1A}
}

@ARTICLE{guillot+19,
       author = {{Guillot}, Sebastien and {Pavlov}, George G. and {Reyes}, Cristobal and {Reisenegger}, Andreas and {Rodriguez}, Luis E. and {Rangelov}, Blagoy and {Kargaltsev}, Oleg},
        title = "{Hubble Space Telescope Nondetection of PSR J2144-3933: The Coldest Known Neutron Star}",
      journal = {\apj},
         year = 2019,
        month = apr,
       volume = {874},
       number = {2},
          eid = {175},
        pages = {175},
          doi = {10.3847/1538-4357/ab0f38},
archivePrefix = {arXiv},
       eprint = {1901.07998},
 primaryClass = {astro-ph.HE},
       adsurl = {https://scixplorer.org/abs/2019ApJ...874..175G}
}

@ARTICLE{potekhin+20,
       author = {{Potekhin}, A.~Y. and {Zyuzin}, D.~A. and {Yakovlev}, D.~G. and {Beznogov}, M.~V. and {Shibanov}, Yu A.},
        title = "{Thermal luminosities of cooling neutron stars}",
      journal = {\mnras},
         year = 2020,
        month = aug,
       volume = {496},
       number = {4},
        pages = {5052-5071},
          doi = {10.1093/mnras/staa1871},
archivePrefix = {arXiv},
       eprint = {2006.15004},
 primaryClass = {astro-ph.HE},
       adsurl = {https://scixplorer.org/abs/2020MNRAS.496.5052P}
}

@ARTICLE{haslam+82,
       author = {{Haslam}, C.~G.~T. and {Salter}, C.~J. and {Stoffel}, H. and {Wilson}, W.~E.},
        title = "{A 408-MHZ All-Sky Continuum Survey. II. The Atlas of Contour Maps}",
      journal = {\aaps},
         year = 1982,
        month = jan,
       volume = {47},
        pages = {1},
       adsurl = {https://scixplorer.org/abs/1982A&AS...47....1H}
}
\bibliographystyle{apj}

\end{document}